%% file: main.tex
\documentclass[12pt,a4paper]{article}
\usepackage[hmargin=23mm,vmargin=16mm]{geometry}
\usepackage[T1]{fontenc}
\usepackage{lmodern,amsmath,amssymb,graphicx,booktabs}
\usepackage[hidelinks]{hyperref}
\usepackage{microtype}
\graphicspath{{figures/}}
\newcommand{\ua}{\ensuremath{\mu\mathrm{A}}}
\title{Design and Evaluation of AQFP Physically Unclonable Functions for Cryogenic Hardware Fingerprinting}
\author{Yunpeng Yao and Olivia Chen\\
\small Cryogenic Computing Lab, Department of Advanced Information Technology,\\
\small Kyushu University}
\date{}

\makeatletter
\let\aqfp@makecaption\@makecaption
\long\def\@makecaption#1#2{{\small\aqfp@makecaption{#1}{#2}}}
\renewcommand\section{\@startsection{section}{1}{\z@}%
  {-2.4ex plus -.5ex minus -.2ex}{1ex plus .2ex}{\normalfont\Large\bfseries}}
\renewcommand\subsection{\@startsection{subsection}{2}{\z@}%
  {-1.5ex plus -.4ex minus -.2ex}{.6ex plus .1ex}{\normalfont\large\bfseries}}
\renewcommand\paragraph{\@startsection{paragraph}{4}{\z@}%
  {1.25ex plus .4ex minus .2ex}{-1em}{\normalfont\normalsize\bfseries}}
\makeatother
\makeatletter
\let\aqfp@normalsize\normalsize
\renewcommand\normalsize{\aqfp@normalsize\fontsize{11pt}{13pt}\selectfont}
\makeatother
\DeclareMathSizes{11}{11}{8}{8}
\makeatletter
\newcommand\aqfptitle{\@title}
\newcommand\aqfpauthor{\@author}
\makeatother
\ifdefined\XeTeXrevision
  \catcode`“=13 \def“{\textquotedblleft}
  \catcode`”=13 \def”{\textquotedblright}
\fi
\begin{document}
\begin{center}
{\LARGE\aqfptitle\par}
\vspace{0.65em}
{\aqfpauthor\par}
\end{center}
\input{sections/abstract}
\input{sections/introduction}

\input{sections/background}
\input{sections/gray_zone}
\input{sections/bfr_history}

\input{sections/experiments}

\input{sections/discussion}

\input{sections/conclusion}

\input{references/references}
\end{document}

%% file: sections/abstract.tex
\begin{abstract}
Cell-to-cell variations of the adiabatic quantum-flux-parametron (AQFP) device offer a basis for low-power cryogenic physically unclonable functions (PUFs).
However, trapped magnetic flux can shift the gray zone center unpredictably and compromise the repeatability of PUF responses.
In this work, we designed PUFs based on AQFP buffers fabricated using the AIST 10~kA/cm$^2$ four-layer planarized high-speed standard process (PHSTP) and experimentally evaluated them at 4.2~K.
By measuring switching thresholds of the buffer under opposite excitation polarities, we extracted a stable differential-mode offset for response generation and used the common-mode offset for compensation.
Across two fabrication runs, eight 32-bit responses showed a mean uniformity of 49.61\% and a mean uniqueness of 51.00\%.
Repeat measurements on one chip more than 30 days apart yielded zero bit errors.
To our knowledge, this is the first experimental demonstration of an AQFP-based PUF circuit.
\end{abstract}

%% file: sections/introduction.tex
\section{Introduction}\label{sec:intro}
Hardware security has become an increasingly important research topic in conventional computing systems.
Physically unclonable functions (PUFs) exploit manufacturing variations to generate reproducible, device-specific fingerprints for hardware identification and authentication~\cite{suh2007}.
Over the past two decades, CMOS-based PUFs have been extensively investigated in academia, with several implementations also reaching commercial applications~\cite{suh2007,guajardo2007,gassend2002,holcomb2009,xiao2014sram,wang2022sram,lee2019sram,tao2016puf,taneja2018}.

Beyond conventional CMOS systems, the development of quantum computers and superconducting computing systems has introduced new requirements for hardware identification and authentication in cryogenic environments~\cite{morris2023,phalak2021}.
Among superconducting logic devices, the adiabatic quantum-flux-parametron (AQFP) buffer is particularly attractive for PUF implementation, owing to its ultra-low energy consumption, compact footprint, and compatibility with cryogenic computing systems~\cite{takeuchi2022,takeuchi2013energy}.
The symmetric circuit structure of an AQFP buffer makes its switching threshold sensitive to fabrication-induced mismatch between its two branches~\cite{comparator2021}.
The resulting device-specific threshold offsets provide a natural source of PUF responses with low hardware overhead.
However, our experimental results reveal that external disturbances, such as flux trapping in superconducting circuits, can introduce substantial threshold shifts across thermal cycles, severely compromising response repeatability.
Therefore, extracting stable device-specific characteristics from AQFP buffers in the presence of such disturbances remains a key challenge for cryogenic PUF implementation using AQFP devices.

To address this problem, we propose an excitation polarity reversal scheme to separate intrinsic and external threshold offsets, enabling reproducible PUF responses through external offset compensation.
We further quantify back-action-induced correlations between successive bits and introduce an isolation inductor to suppress these correlations, thereby improving the stability of PUF readout.
Based on these design principles, we implemented AQFP buffer-based PUFs with parallel and serial readout architectures using the AIST 10-kA/cm$^2$ four-layer planarized high-speed standard process (PHSTP).
Measurements at 4.2~K with 100~kHz excitation yielded a mean uniformity of $49.61\%$ and a mean uniqueness of $51.00\%$ across eight 32-bit PUF responses from two fabrication runs at a challenge voltage of $V_m=0\,\mathrm{mV}$.
Furthermore, repeated measurements of a 16-bit PUF more than 30~days apart yielded zero bit errors, demonstrating long-term response stability.
To the best of our knowledge, this work presents the first experimental demonstration of an AQFP-based PUF, establishing its feasibility for hardware identification in cryogenic computing systems.

%% file: sections/background.tex
\section{Background}

\subsection{Physically Unclonable Functions and Prior Work}
PUFs are commonly divided into weak and strong PUFs according to the number of challenge--response pairs (CRPs) they provide~\cite{delvaux2014,delvaux2015}, as illustrated in Fig.~\ref{fig:puf-background}(a).
A weak PUF offers a limited number of CRPs, and its response is typically used for device-specific key generation.
To ensure reproducibility, an error-correcting code (ECC) generates public helper data $W$ during enrollment, which are subsequently used to reconstruct the original response $R$ from a fresh readout $R'$~\cite{delvaux2015,dodis2008}.
A strong PUF offers a challenge space that grows exponentially with circuit size and supports authentication by comparing regenerated responses with the CRPs stored during enrollment~\cite{delvaux2014}.
Weak PUFs avoid storing secret keys in non-volatile memory and can utilize existing on-chip circuits~\cite{guajardo2007,holcomb2009,delvaux2014}, but they generally require error correction, and their public helper data may leak response entropy~\cite{delvaux2015}.
Strong PUFs support lightweight authentication without on-chip error correction but may be vulnerable to machine-learning modeling attacks~\cite{ruhrmair2010}.

The PUF concept originated from the optical physical one-way function proposed by Pappu et al.~\cite{pappu2002} and was subsequently extended to silicon circuits by exploiting manufacturing-induced delay variations~\cite{gassend2002}.
Fig.~\ref{fig:puf-background}(b) shows SRAM and arbiter PUFs as representative silicon implementations.
In an SRAM PUF, the mismatch between cross-coupled inverters determines the power-up state, with the cell address and power-up state serving as the challenge and response, respectively~\cite{guajardo2007,holcomb2009}.
In an arbiter PUF, the challenge configures the paths of two racing signals, and their relative arrival times determine the response~\cite{suh2007}.
More recently, PUF research has extended to cryogenic and quantum systems.
Morris et al.~\cite{morris2023} evaluated SRAM PUFs cooled in liquid nitrogen to approximately 77~K.
Phalak et al.~\cite{phalak2021} demonstrated a qubit-based PUF on IBM superconducting quantum processors, where the challenge determines the qubit rotation angles and the response is derived from repeated measurement statistics.
Bathalapalli et al.~\cite{bathalapalli2025qpuf2} extended this approach to an eight-qubit circuit, reporting an average full-response reproducibility of approximately $30\%$.
While these studies demonstrate the feasibility of qubit-based PUFs for quantum hardware identification, improving response repeatability remains an important challenge.
In this context, AQFP buffers offer an alternative physical basis for implementing PUFs in cryogenic environments, as discussed in the next subsection.

\subsection{AQFP Buffer Operation and Gray-Zone Characteristics}

\begin{figure}[t]
\centering
\includegraphics[width=\linewidth]{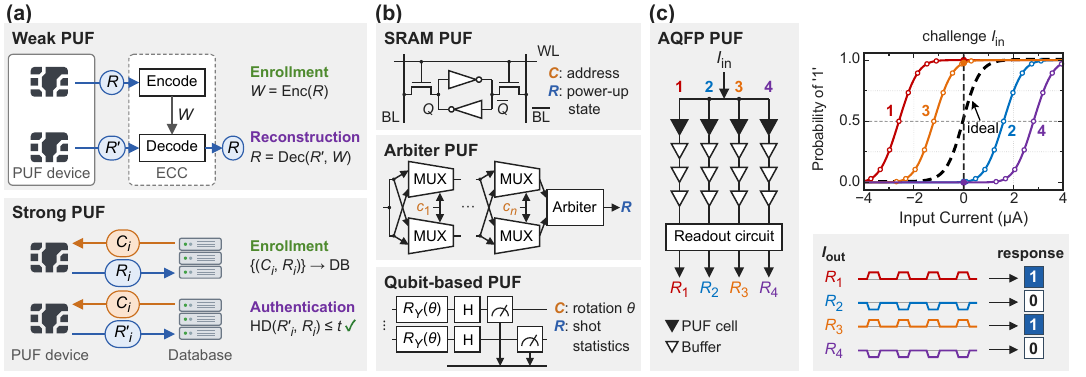}
\caption{PUF operating principles and representative implementations.
(a) Operating principles of weak and strong PUFs.
(b) Representative PUF implementations based on different physical mechanisms.
(c) Concept of PUF response generation using AQFP buffers.}
\label{fig:puf-background}
\end{figure}

As the basic element of AQFP logic, the AQFP buffer produces a positive or negative output current according to the polarity of its input current $I_{\mathrm{in}}$, representing logic 1 or 0, respectively~\cite{takeuchi2013aqfp}.
When $I_{\mathrm{in}}$ is close to zero, thermal noise induces stochastic switching, and the probability $p(I_{\mathrm{in}})$ of obtaining a logic 1 at the output gradually transitions from 0 to 1.
The corresponding range of input currents is referred to as the gray zone~\cite{filippov1995}.
The gray-zone threshold $I_{\mathrm{th}}$ and width $\Delta I_{\mathrm{th}}$ are defined by $p(I_{\mathrm{th}})=0.5$ and $\Delta I_{\mathrm{th}}=1/p'(I_{\mathrm{th}})$, respectively~\cite{comparator2021}.

Previous studies on AQFP random number generators found that the gray zone shifts away from zero because of circuit parameter variations~\cite{luo2022,luo2021lowauto}.
This shift gives each buffer a natural threshold offset from the ideal value $I_{\mathrm{th}}=0$, shown as the curves in Fig.~\ref{fig:puf-background}(c), and makes the AQFP buffer a potential cryogenic PUF candidate.
The circuit diagram in Fig.~\ref{fig:puf-background}(c) illustrates the concept of PUF response generation using AQFP buffers.
A common challenge current $I_{\mathrm{in}}$ is applied to all PUF cells, and the response bit of each cell is determined as logic 1 ($p>0.5$) or logic 0 ($p<0.5$) according to its individual threshold offset, yielding a device-specific PUF response.
Unfortunately, our experimental results reveal that the switching threshold offsets can vary across thermal cycles, so an additional PUF enrollment process is required to achieve stable readout, as discussed in the next section.

%% file: sections/gray_zone.tex
\section{AQFP PUF Design and Response Generation}\label{sec:grayzone}

\subsection{Threshold Offset and Its Variation}

\begin{figure}[!htbp]
\centering
\includegraphics[width=\linewidth]{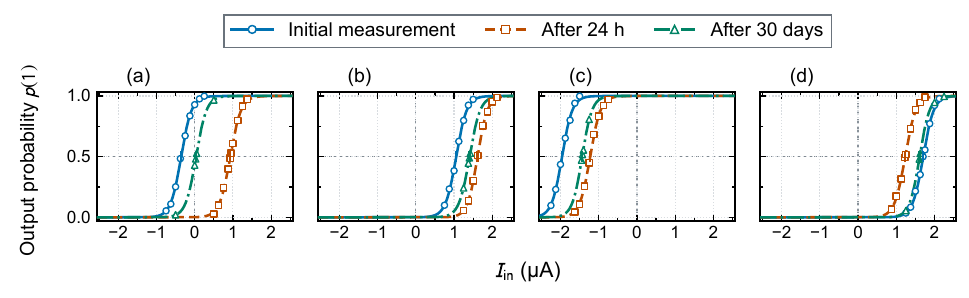}
\caption{Temporal variation of the switching characteristics of four AQFP buffer cells.
(a)--(d) Measured gray-zone curves of cells 1--4, respectively, at three measurement times.}
\label{fig:time-dependent-grayzone}
\end{figure}

Our measurements at 4.2~K reveal that the gray-zone curves of AQFP cells exhibit unpredictable drift across thermal cycles performed at different time intervals, as shown in Fig.~\ref{fig:time-dependent-grayzone}, compromising readout repeatability.

\begin{figure}[!htbp]
\centering
\includegraphics[width=\linewidth]{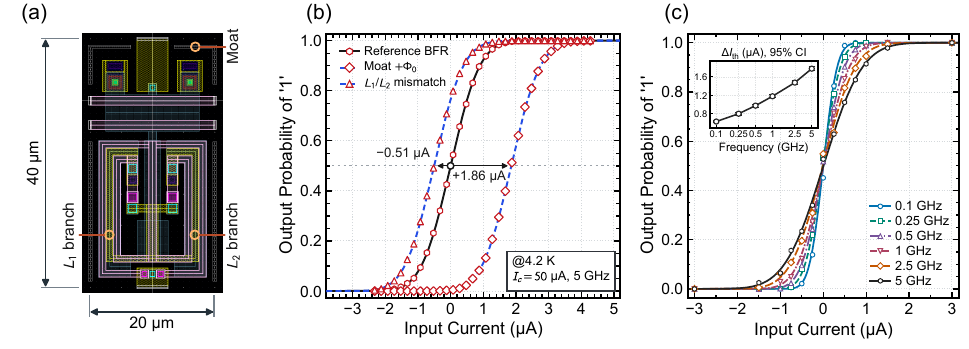}
\caption{Gray-zone characteristics of the AQFP buffer.
(a) Layout of the AQFP buffer.
(b) Simulated gray-zone curves with one flux quantum $\Phi_0$ trapped in the moat and a buffer with $L_1$/$L_2$ mismatch.
(c) Simulated gray-zone curves at different excitation frequencies}
\label{fig:buffer-grayzone}
\end{figure}

To investigate the origin of this drift, we simulated the gray-zone characteristics of the AQFP buffer whose layout in the AIST PHSTP is shown in Fig.~\ref{fig:buffer-grayzone}(a).
As shown in Fig.~\ref{fig:buffer-grayzone}(b), both fabrication mismatch and trapped flux shift the gray-zone threshold: at 4.2~K and 5~GHz, a 1.66\% branch-inductance mismatch shifts $I_{\mathrm{th}}$ by $-0.51\,\ua$, whereas one trapped flux quantum shifts it by $+1.86\,\ua$.
In this work, we refer to these shifts as the intrinsic offset and the external offset, respectively.
Fig.~\ref{fig:buffer-grayzone}(c) shows that raising the excitation frequency from 0.1 to 5~GHz broadens the gray zone, increasing $\Delta I_{\mathrm{th}}$ from $0.63$ to $1.78\,\ua$, but does not shift the threshold, indicating that the excitation frequency is not a source of the offset.
The intrinsic offset is fixed after fabrication and thus provides a stable basis for the PUF response, whereas the external offset can change between thermal cycles as the trapped-flux configuration changes~\cite{fourie2021moat,blackburn2023synchronizer}.
In light of these findings and previous reports~\cite{yamauchi2024dualmode}, we hypothesize that flux trapping is the primary cause of the observed drift over time.
To achieve stable and reproducible PUF readout, a method for extracting the intrinsic offset is presented in the following subsection.

\subsection{Intrinsic Offset Extraction and Response Generation}\label{sec:reversal-compensation}
\begin{figure}[!htbp]
\centering
\includegraphics[width=\linewidth]{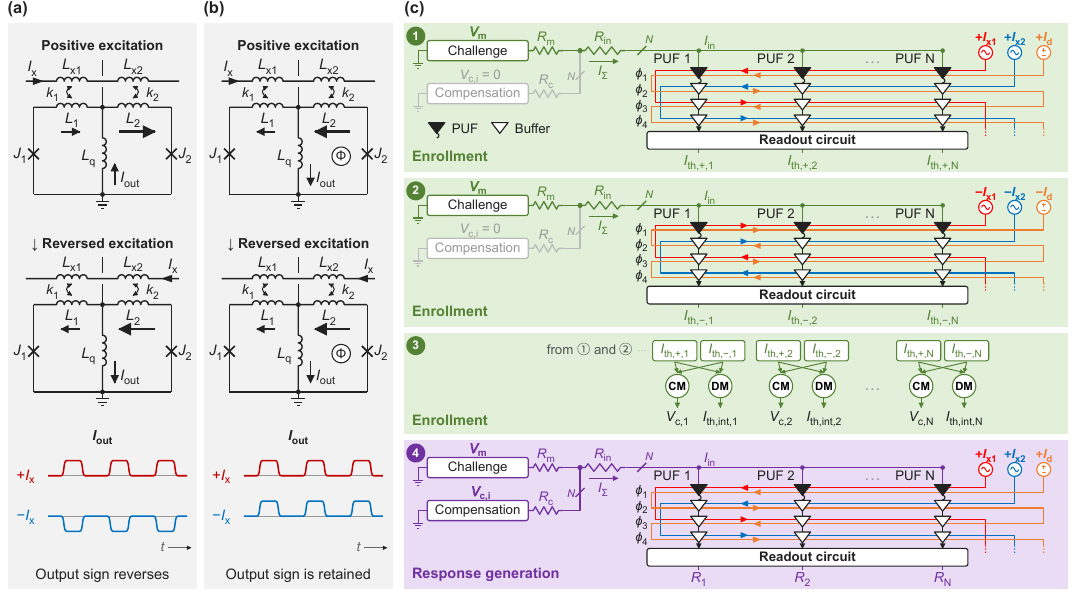}
\caption{Offset decomposition and compensated PUF readout.
(a) Effect of excitation polarity reversal on the intrinsic offset.
(b) Effect of excitation polarity reversal on the external offset.
(c) Proposed PUF enrollment and compensated response generation procedure.}\label{fig:reversal-and-readout}
\end{figure}

As illustrated in Fig.~\ref{fig:reversal-and-readout}(a), changing the polarity of the excitation current $I_x$ reverses the sign of the buffer output induced by branch mismatch, whereas the trapped flux remains unchanged.
The gray-zone thresholds under positive ($I_{\mathrm{th},+}$) and negative ($I_{\mathrm{th},-}$) excitation therefore exhibit opposite shifts due to branch mismatch and identical shifts due to trapped flux.
Accordingly, the intrinsic offset $I_{\mathrm{th, int}}$ and the external offset $I_{\mathrm{th, ext}}$ can be extracted as the differential-mode and common-mode components of the two thresholds, respectively, as expressed in Eq.~\eqref{eq:polarity-components}:
\begin{equation}
    I_{\mathrm{th,int}}=\frac{I_{\mathrm{th},+}-I_{\mathrm{th},-}}{2},
    \qquad
    I_{\mathrm{th,ext}}=\frac{I_{\mathrm{th},+}+I_{\mathrm{th},-}}{2}.
    \label{eq:polarity-components}
\end{equation}
Since the offset caused by flux trapping tends to vary across thermal cycles, this contribution should be removed to ensure stable PUF responses.
We therefore propose an offset decomposition scheme for PUF enrollment and response generation using an AQFP buffer, as illustrated in Fig.~\ref{fig:reversal-and-readout}(c).
In step (1), the threshold $I_{\mathrm{th},+,i}$ of each PUF cell $i$ is measured under positive excitation.
In step (2), both the AC excitation currents and the DC bias are reversed to obtain the corresponding threshold $I_{\mathrm{th},-, i}$.
In step (3), the intrinsic and external offsets of each cell are extracted using Eq.~\eqref{eq:polarity-components}, and $V_{c,i}$ is calculated offline from $I_{\mathrm{th,ext},i}$.
In step (4), positive excitation is restored, and the challenge voltage \(V_m\) is applied. 
The corresponding compensation voltage \(V_{c,i}\) is then applied to each cell, allowing its response to be read directly from the hardware.
The response bit $R_i$ of cell $i$ is determined by its output probability $p_i$ according to Eq.~\eqref{eq:response-bit}:
\begin{equation}
    R_i=
    \begin{cases}
        1, & p_i>0.5,\\
        0, & p_i<0.5,
    \end{cases}
    \label{eq:response-bit}
\end{equation}
where $p_i$ denotes the probability of obtaining a logic 1 at the output of cell $i$. 
It should be noted that steps (1)--(3) must be repeated after each thermal cycle to update the compensation voltage $V_{c,i}$ because the external offset may vary.
For a 16-bit PUF, the complete enrollment and response readout procedure took approximately 10~min.

In practical measurement, $V_m$ and $V_{c, i}$ are applied through external resistors $R_m$ and $R_c$, respectively.
With the current through $R_{\mathrm{in}}$ divided equally among the $N$ cells, the input current of cell $i$ at its compensation setting is
\begin{equation}
    I_{\mathrm{in},i}=\frac{I_\Sigma(V_m,V_{c,i})}{N}
    =\frac{R_c V_m+R_m V_{c,i}}{ND},\quad
    D=R_mR_c+R_{\mathrm{in}}(R_m+R_c).
    \label{eq:input-conversion}
\end{equation}
Setting the compensation current to $I_{\mathrm{th,ext},i}$ in Eq.~\eqref{eq:input-conversion} gives the required compensation voltage $V_{c,i}$.
Applying the decision rule in Eq.~\eqref{eq:response-bit} to $K$ readouts of cell $i$, the compensation voltage and response bit are given by Eq.~\eqref{eq:compensated-conversion}:
\begin{equation}
    V_{c,i}=\frac{ND}{R_m}I_{\mathrm{th,ext},i},
    \qquad
    R_i=\begin{cases}
        1, & K_{1,i}/K>0.5,\\
        0, & K_{1,i}/K<0.5,
    \end{cases}
    \label{eq:compensated-conversion}
\end{equation}
where $K_{1,i}$ is the number of logic-1 outputs observed in $K$ readouts after compensation.

%% file: sections/bfr_history.tex
\subsection{Mitigation of Buffer Back-Action}\label{sec:design}

\begin{figure}[!htbp]
\centering
\includegraphics[width=\linewidth]{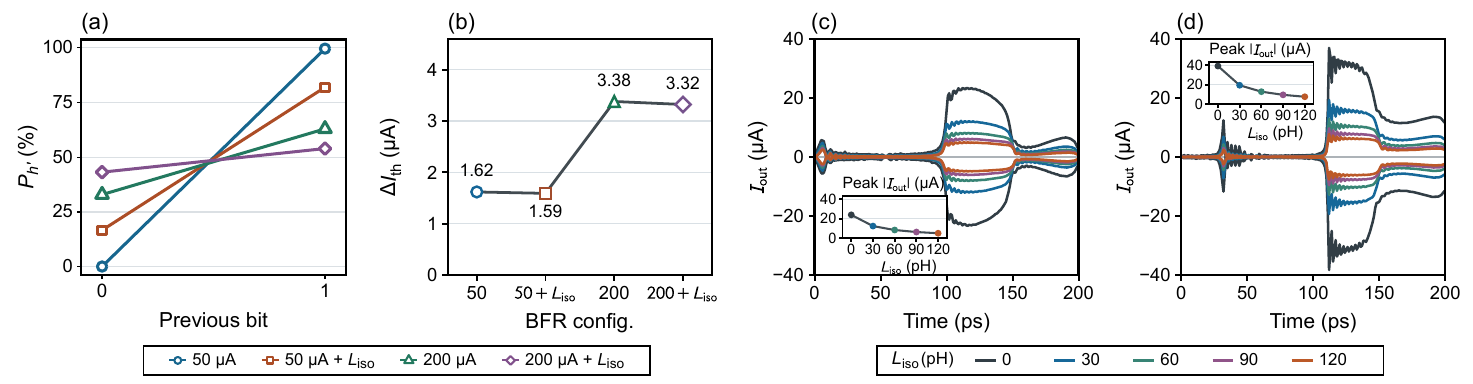}
\caption{Buffer design for reliable PUF readout.
(a) Conditional output probability $P_{h'}$ for different buffer configurations.
(b) Gray-zone width $\Delta I_{\mathrm{th}}$ for different buffer configurations.
(c) Output current waveforms of the $50\,\ua$ buffer with different $L_{\mathrm{iso}}$ values.
(d) Output current waveforms of the $200\,\ua$ buffer with different $L_{\mathrm{iso}}$ values.
The insets show the peak output current magnitude versus $L_{\mathrm{iso}}$.}
\label{fig:buffer-history}
\end{figure}

Back-action from downstream buffers can introduce correlations between successive output bits in the gray-zone region of AQFP buffer chains~\cite{luo2021lowauto,luo2021nonadiabatic}, which may compromise the accurate determination of the switching threshold $I_{\mathrm{th}}$ during PUF enrollment.
We investigated these correlations using JoSIM~\cite{josim2019} simulations of a sensing buffer with different configurations followed by six receiving buffer stages at 5~GHz and 4.2~K.
In each trial, a preset current of $\pm10\,\ua$ was first applied to set the preceding bit $h\in\{0,1\}$ throughout the buffer chain, followed by an input current of $0\,\ua$ corresponding to the ideal gray-zone midpoint.
The probability $P_{h'}$ of the next bit $h'$ being 1 was estimated from 10,000 trials for each buffer configuration and preceding-bit state.
As shown in Fig.~\ref{fig:buffer-history}(a), the buffer output tends to follow the preceding bit.
For $I_c=50\,\ua$, $P(1\mid h)$ increased from $0.1\%$ to $99.7\%$ as $h$ changed from 0 to 1 with direct coupling, and from $16.7\%$ to $82.0\%$ with $L_{\mathrm{iso}}=60\,\mathrm{pH}$.
For $I_c=200\,\ua$, the corresponding probabilities were $32.9\%$ and $63.0\%$ with direct coupling, and $43.2\%$ and $54.0\%$ with the same isolation inductor.
These results demonstrate that increasing the junction critical current and introducing interstage isolation can substantially suppress correlations between successive bits, potentially reducing bit errors during PUF readout.

In addition, as the buffer junction critical current increases from $50$ to $200\,\ua$, the gray-zone width increases by approximately $108.9\%$ in both the direct-coupling case and the case with $L_{\mathrm{iso}}=60\,\mathrm{pH}$, as shown in Fig.~\ref{fig:buffer-history}(b).
Notably, for a fixed switching threshold, the wider gray zone does not alter the PUF response determined by the criterion $p>0.5$.
Another design consideration is the reduction in output current caused by the isolation inductor.
As shown in Fig.~\ref{fig:buffer-history}(c) and (d), increasing $L_{\mathrm{iso}}$ reduces the peak output current delivered to the receiver.
At $L_{\mathrm{iso}}=60\,\mathrm{pH}$, the peak magnitude decreases from $23.91$ to $8.37\,\ua$ for the $50\,\ua$ buffer and from $39.25$ to $12.94\,\ua$ for the $200\,\ua$ buffer.
Considering the trade-off between suppressing the correlation-induced threshold shift and maintaining sufficient output current, we selected $L_{\mathrm{iso}}=60\,\mathrm{pH}$ for the $200\,\ua$ sensing buffer, keeping the peak output current above $10\,\ua$.

%% file: sections/experiments.tex
\section{Experimental Validation at 4.2 K}\label{sec:experiments}

\subsection{PUF Implementation and Measurement Setup}\label{sec:protocol}
\begin{figure}[!htbp]
\centering
\includegraphics[width=\linewidth]{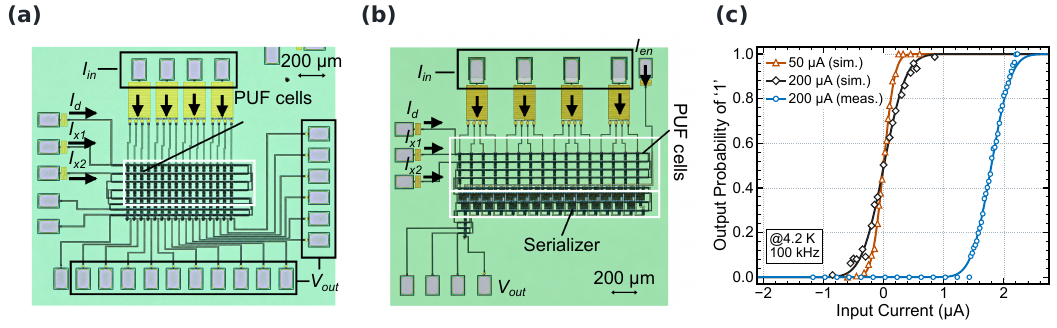}
\caption{(a) Parallel-readout PUF micrograph. (b) Serial-readout PUF micrograph. (c) Comparison of simulated and measured gray-zone curves.}
\label{fig:margin}
\end{figure}

We characterized parallel- and serial-readout PUFs fabricated in the AIST PHSTP at 4.2~K. Fig.~\ref{fig:margin}(a) and (b) show micrographs of the parallel- and serial-readout chips, respectively.
Fig.~\ref{fig:margin}(c) shows simulated gray-zone widths of $0.37\,\ua$ for the buffer ($I_c=50\,\ua$) and $0.73\,\ua$ for the PUF cell ($I_c=200\,\ua$).
The measured gray-zone width of the PUF cell was $0.65\,\ua$, approximately $11\%$ lower than the simulated value. The center of the measured gray zone was offset by $+1.79\,\ua$ (positive excitation).

We followed the enrollment and response generation procedure shown in Fig.~\ref{fig:reversal-and-readout}(c). The measurement circuit used $R_m=R_c=1\,\mathrm{k}\Omega$ and $R_{\mathrm{in}}=10\,\mathrm{k}\Omega$, with $N=4$ for readout.
For each response bit $R_i$, the corresponding output probability $p_i$ was estimated from 1,000 excitation cycles.
Tab.~\ref{tab:groups} summarizes the information on the PUF chips evaluated in our experiments. 
Each group comprises 32 PUF bits, with Groups A and C each formed by combining two 16-bit PUF chips.
\input{tables/groups}

\subsection{Response Stability and Device-to-Device Variation}\label{sec:metrics}

\begin{figure}[!htbp]
\centering
\includegraphics[width=\linewidth,height=.84\textheight,keepaspectratio]{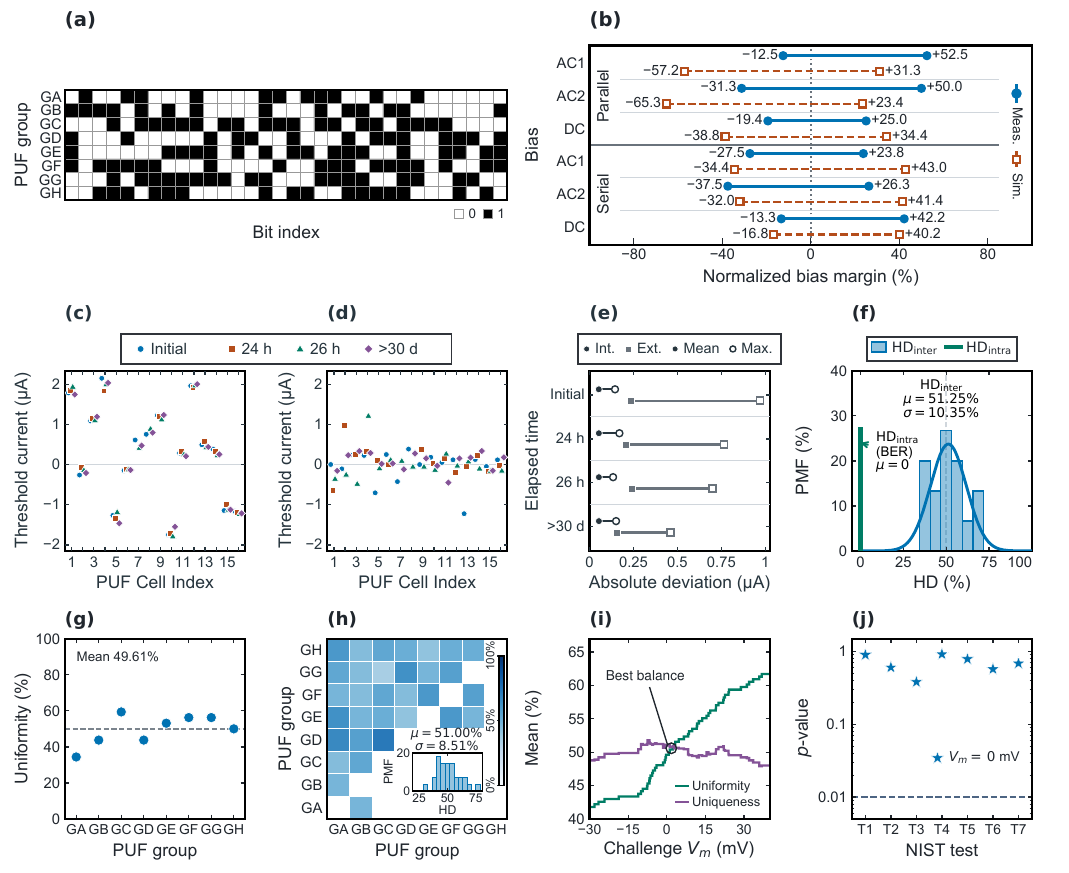}
\caption{Experimental results and performance evaluation of proposed PUFs.
(a) Measured PUF response patterns.
(b) Comparison of measured and simulated operating margins.
(c) Temporal variation of intrinsic threshold offsets.
(d) Temporal variation of external threshold offsets.
(e) Mean and maximum absolute deviations of the threshold offsets.
(f) Intra- and inter-response Hamming distance distributions.
(g) Response uniformity.
(h) Response uniqueness.
(i) Challenge dependence of uniformity and uniqueness.
(j) NIST test results for the concatenated 256-bit response.}
\label{fig:population}
\end{figure}

Fig.~\ref{fig:population}(a) shows all eight 32-bit PUF responses obtained at zero challenge ($V_m=0$) from the groups in Tab.~\ref{tab:groups}. We display the responses as a binary map~\cite{liucnt2025}, with one group per row, one bit per column, and white and black squares denoting 0 and 1, respectively.

\paragraph{Operating margins.}
The operating margins of the 16-bit parallel- and serial-readout PUFs were measured by varying AC1, AC2, and DC individually while maintaining the other two biases at their nominal values.
Fig.~\ref{fig:population}(b) compares the measured and simulated operating margins normalized to their respective nominal bias values.
For the parallel-readout PUF, the measured operating margin widths across AC1, AC2, and DC were on average $24.7\%$ narrower than those obtained from simulations.
For the serial-readout PUF, the shifts were less pronounced, with an average reduction in margin width of $16.5\%$. 
According to the fabrication report, the junction critical currents were up to $8.7\%$ below
their nominal values, which may have contributed to the discrepancies between the measured and
simulated margins.

\paragraph{Reliability.}
Response repeatability is evaluated using the normalized intra-response Hamming distance (HD) between the initial response $\mathbf{r}^{(0)}$ and a subsequent response $\mathbf{r}^{(t)}$ obtained from the same device under the same challenge, as defined in Eq.~\eqref{eq:reliability-intra-hd}:
\begin{equation}
    \mathrm{HD}_{\mathrm{intra}}(0,t)=\frac{100\%}{L}\sum_{k=1}^{L}\left|r_k^{(0)}-r_k^{(t)}\right|,
    \label{eq:reliability-intra-hd}
\end{equation}
where $L$ is the response bit length.
To evaluate long-term response repeatability and the stability of the two threshold components, we measured the intrinsic and external threshold offsets of the C7 chip in PUF Group A initially, after 24~h, after 26~h, and after more than 30~days, as shown in Fig.~\ref{fig:population}(c) and (d).
The measurements at 24~h and after more than 30~days followed full thermal cycles between 4.2~K and room temperature.
The measurement at 26~h followed a defluxing procedure, in which the chip was raised above the liquid helium level within the dewar and reimmersed two hours later.
At 24~h, two PUF cells (7 and 8) could not be read out due to flux trapping.
After a defluxing procedure, the complete 16-bit PUF response was successfully obtained two hours later (at 26~h).
For each PUF cell, the absolute deviations of the intrinsic and external offsets from their respective means across all available measurement sessions were calculated.
Fig.~\ref{fig:population}(e) shows the mean and maximum absolute deviations of the intrinsic and external offsets across all valid PUF cells at each measurement time.
The mean absolute deviations ranged from $0.0525$ to $0.0532\,\ua$ for the intrinsic component and from $0.1538$ to $0.2383\,\ua$ for the external component.
The corresponding maximum absolute deviations ranged from $0.1339$ to $0.1698\,\ua$ and from $0.4606$ to $0.9710\,\ua$, respectively.
After more than 30~days, the mean and maximum absolute deviations of the intrinsic component changed by only $1.31\%$ and $4.08\%$, respectively, relative to the initial measurement, whereas those of the external component changed by $35.22\%$ and $52.57\%$, respectively.
These results highlight the greater temporal stability of the intrinsic offset and the importance of compensating for the external offset to ensure reliable PUF readout.
Using Eq.~\eqref{eq:response-bit} and Eq.~\eqref{eq:reliability-intra-hd}, we obtained zero intra-response HD between the initial and final 16-bit C7 responses at $V_m=0$, and Fig.~\ref{fig:population}(f) also shows a mean inter-response HD of $51.25\%$ between C7 and the other fifteen 16-bit blocks.

\paragraph{Uniformity.}
Uniformity characterizes the balance between logic 0 and logic 1 in a PUF response, with an ideal value of $50\%$.
For the $i$th PUF response $\mathbf{r}_i=(r_{i,1},\ldots,r_{i,L})$, the individual uniformity $U_i$ and the mean uniformity $\overline{U}$ are defined in Eq.~\eqref{eq:puf-uniformity}:
\begin{equation}
    U_i=\frac{100\%}{L}\sum_{k=1}^{L}r_{i,k},
    \qquad
    \overline{U}=\frac{1}{M}\sum_{i=1}^{M}U_i,
    \label{eq:puf-uniformity}
\end{equation}
where $L$ is the response length and $M$ is the number of PUF groups.
Fig.~\ref{fig:population}(g) shows the uniformity of the eight 32-bit PUF responses at $V_m=0$, calculated using Eq.~\eqref{eq:puf-uniformity}.
The mean uniformity of $49.61\%$ indicates a nearly balanced distribution of logic 0 and logic 1 across the evaluated PUF responses.

\paragraph{Uniqueness.}
For two PUF groups $i$ and $j$ evaluated at the same challenge, we calculate their normalized Hamming distance $\mathrm{HD}_{ij}$. Uniqueness is the mean of these distances over all distinct group pairs:
\begin{equation}
  \mathrm{HD}_{ij}=\frac{100\%}{L}\sum_{k=1}^{L}\left|r_{i,k}-r_{j,k}\right|,\qquad \overline{\mathrm{HD}}_{\mathrm{inter}}=\frac{2}{M(M-1)}\sum_{1\le i<j\le M}\mathrm{HD}_{ij}.
  \label{eq:puf-uniqueness}
\end{equation}
Using Eq.~\eqref{eq:puf-uniqueness}, we calculated the normalized inter-group HD for each of the 28 distinct pairs of 32-bit responses at $V_m=0$ and averaged the pairwise values. Fig.~\ref{fig:population}(h) shows the pairwise distances and their distribution. The mean inter-group HD was $51.00\%$, close to the ideal value of $50\%$, with a standard deviation of $8.51\%$.

\paragraph{Challenge calibration and response quality.}
Our experimental results show that applying different challenges changes the PUF responses and consequently affects their quality.
Fig.~\ref{fig:population}(i) shows the uniformity and uniqueness of the measured PUFs as functions of the challenge voltage $V_m$.
The uniformity increases monotonically with $V_m$ and reaches approximately $50\%$ at $V_m = 1.8\,\mathrm{mV}$, where the uniqueness also approaches its ideal value (50.39\% and 50.78\%, respectively).
Ideally, this operating point is expected to occur at $V_m=0$.
The observed offset is considered to arise primarily from statistical fluctuations associated with the limited sample size ($G=8$), although systematic biases arising from residual trapped flux or fabrication imperfections may also contribute.
Further measurements with a larger sample size are needed to distinguish between these possible causes.
Nevertheless, regardless of the origin of this offset, response quality can potentially be improved through enrollment-time calibration.
In SRAM PUFs, stable cells can be selected during enrollment by varying test conditions~\cite{xiao2014sram,wang2022sram}, and control of the power-up conditions can improve response reproducibility~\cite{lee2019sram}.
A challenge voltage sweep during enrollment may therefore help identify a suitable operating point for a given batch of PUFs based on uniformity and uniqueness.
It should be noted that varying $V_m$ changes the PUFs responses by shifting the operating points of all cells simultaneously, resulting in a limited CRP space characteristic of weak PUFs.
Here, we simply suggest adjusting $V_m$ during enrollment to improve response quality.

At the nominal operating point of $V_m=0\,\mathrm{mV}$, we concatenated the eight raw 32-bit responses in the row order shown in Fig.~\ref{fig:population}(a) to form a single 256-bit sequence for further statistical evaluation of response quality over a longer bit sequence.
Fig.~\ref{fig:population}(j) shows the $p$-values for seven statistical tests from NIST SP~800-22~\cite{nist} applied to this sequence.
T1--T7 denote monobit frequency, block frequency (32-bit blocks), runs, longest run of ones (8-bit blocks), approximate entropy ($m=2$), and forward and backward cumulative sums.
All seven $p$-values exceeded the significance level of $0.01$, with the lowest value of $0.3821$ obtained in the runs test.

\subsection{Calibrated Serial Readout}\label{sec:serial}
\begin{figure}[!htbp]
\centering
\includegraphics[width=\linewidth]{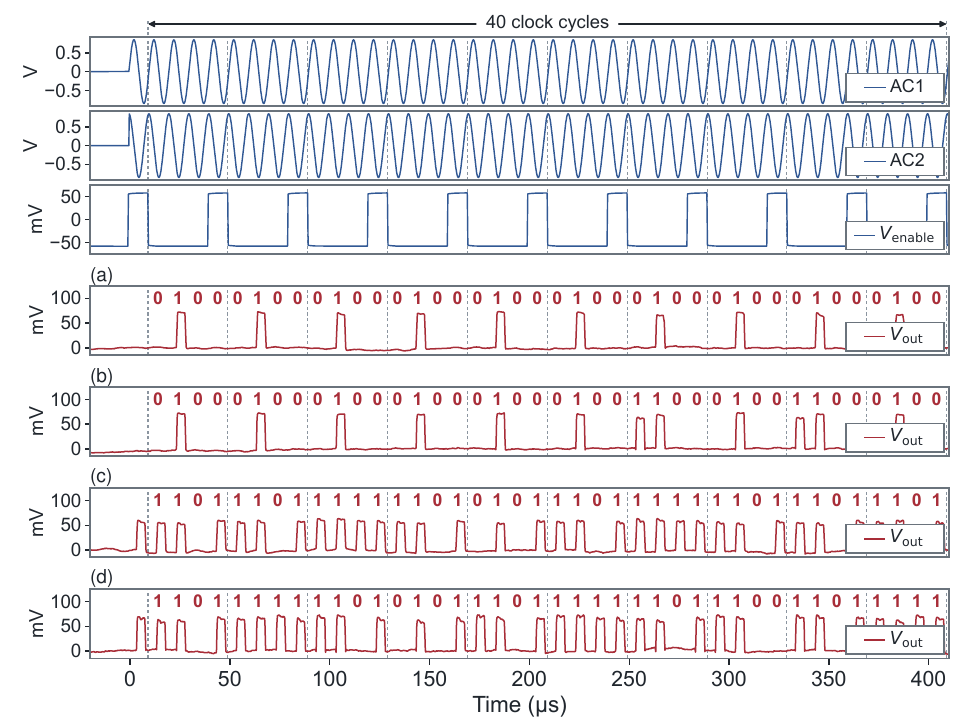}
\caption{Four-bit serial readout. Output waveforms at $V_m=0\,\mathrm{mV}$ on (a) Day~1 and (b) Day~7, and at $V_m=14.7\,\mathrm{mV}$ on (c) Day~1 and (d) Day~7.}
\label{fig:serial}
\end{figure}
Fig.~\ref{fig:serial} shows the measured waveform of a four-bit serial readout PUF at 4.2~K with 100~kHz AC excitation.
The first two traces show the AC1 and AC2 excitation signals, and the third trace shows the serializer enable signal, a 25~kHz pulse train with a 25\% duty cycle.
The remaining four traces show the PUF outputs measured at two challenge voltages ($V_{m1}=0\,\mathrm{mV}$ and $V_{m2}=14.7\,\mathrm{mV}$) on Day~1 and Day~7.
The figure shows only 40 AC clock cycles (10 clock cycles per cell), with dashed lines delimiting ten four-bit frames, whereas Tab.~\ref{tab:calibration} presents the statistical results obtained over 4,000 clock cycles.
For both Day~1 and Day~7, the most frequent response word in the displayed traces is $0100$ at $V_m=0\,\mathrm{mV}$ and $1101$ at $V_m=14.7\,\mathrm{mV}$.
\input{tables/serializer_calibration}

In Tab.~\ref{tab:calibration}, $V_c$ denotes the calibration voltage obtained during each enrollment session, and $p_{c1}$ and $p_{c2}$ denote the probabilities of logic 1 at $V_{m1}$ and $V_{m2}$, respectively.
Over seven days, the maximum absolute changes in $p_{c1}$ and $p_{c2}$ were only 0.29\% and 0.58\%, respectively.

%% file: tables/groups.tex
\begin{table}[!htbp]
\centering\small
\caption{Sources of the 32-bit PUF responses by fabrication run.}
\label{tab:groups}
\begin{tabular*}{0.94\linewidth}{@{\extracolsep{\fill}}cccccc@{}}
\toprule
Group & Batch & Chips & Group & Batch & Chips \\
\midrule
A & PHSTP 301 No.~1 (C7 + F7)   & 2 & E & PHSTP 302 No.~1 (F1) & 1 \\
B & PHSTP 301 No.~1 (F4)        & 1 & F & PHSTP 302 No.~1 (F4) & 1 \\
C & PHSTP 301 No.~2 (F10 + C10) & 2 & G & PHSTP 302 No.~2 (F1) & 1 \\
D & PHSTP 301 No.~2 (F1)        & 1 & H & PHSTP 302 No.~2 (F4) & 1 \\
\bottomrule
\end{tabular*}
\end{table}

%% file: tables/serializer_calibration.tex
\begin{table}[!htbp]\centering\small
\caption{Calibration results of the four-bit serial-readout PUF over seven days.}
\label{tab:calibration}
\begin{tabular}{ccccccc}
\toprule
&\multicolumn{3}{c}{Day 1}&\multicolumn{3}{c}{Day 7}\\
\cmidrule(lr){2-4}\cmidrule(lr){5-7}
PUF & $V_c$ (mV) & $p_{c1}$ (\%) & $p_{c2}$ (\%) & $V_c$ (mV) & $p_{c1}$ (\%) & $p_{c2}$ (\%)\\
\midrule
1 & 33.52 & 5.01 & 89.66 & -50.37 & 5.30 & 90.19\\
2 & -52.38 & 98.04 & 99.99 & -87.74 & 97.97 & 99.99\\
3 & -45.19 & 0.25 & 29.28 & 53.90 & 0.25 & 28.83\\
4 & 74.61 & 4.18 & 87.74 & 22.88 & 3.97 & 87.16\\
\midrule
Modal word & & 0100 & 1101 & & 0100 & 1101\\
\bottomrule
\end{tabular}
\end{table}

%% file: sections/discussion.tex
\section{Discussion}\label{sec:discussion}

\subsection{Toward Simplified PUF Readout}
Our experimental results indicate that measuring the switching thresholds under both excitation polarities is necessary to separate the intrinsic offset from the external offset, although this introduces additional measurement steps.
Optimizing the geometry and placement of moats may reduce the coupling of trapped flux to AQFP cells~\cite{fourie2021moat}.
If the residual threshold shift is sufficiently small compared with the decision margin, stable PUF readout may be achievable using only one excitation polarity with acceptable response stability.

The present readout estimates the switching probability from repeated excitation cycles, which may introduce statistical uncertainty, particularly when the switching probability is close to the decision threshold of $50\%$.
Given the PUF performance demonstrated by our experimental results, we suggest that future AQFP-based PUF designs should place greater emphasis on transitioning from probability-based decisions to single-shot readout.
Although this single-shot readout can currently be implemented using additional peripheral readout circuits, such as counters, this approach incurs considerable hardware overhead.

\subsection{Comparison with Prior PUFs}
To better understand the characteristics and potential advantages of AQFP-based PUFs, Tab.~\ref{tab:puf-comparison} compares representative PUF implementations.
The comparator-based CMOS PUF proposed in Ref.~\cite{tao2016puf} shares a similar physical principle with the proposed AQFP PUF, as both exploit fabrication-induced mismatch in nominally symmetric circuits for response generation.
Through simulations, the CMOS study demonstrated the feasibility of exploiting this physical mechanism for PUF response generation.

For PUFs operating at cryogenic temperatures, response repeatability remains an important consideration.
~\cite{morris2023} characterized the power-up responses of commercial SRAMs cooled in liquid nitrogen to approximately 77~K, covering a large population of $13\times64$K PUF bits.
Nearly $20\%$ of the response bits changed after a thermal cycle between room temperature and 77~K with a measurement interval of approximately 23~min.
Phalak et al.~\cite{phalak2021} generated 25-bit quantum fingerprints on two IBM quantum processors by quantizing the measurement probabilities of five qubits from 1,024 shots per experiment.
The reported mean bit error rate (BER) and inter-device uniqueness were $8.88\%$ and $55.3\%$, respectively.
Bathalapalli et al.~\cite{bathalapalli2025qpuf2} further investigated an eight-qubit PUF on IBM's Sherbrooke and Brisbane processors from 2,048 shots per job as the PUF response.
The reported full-response reproducibility was $20\%$ and $40\%$, respectively, with an inter-device uniqueness of $28\%$.
Although these studies demonstrate the feasibility of hardware fingerprinting in cryogenic environments, their results also highlight the importance of improving response repeatability.

In the proposed AQFP PUFs, response stability is addressed by separating the relatively stable intrinsic threshold offsets from the external offsets that vary across thermal cycles.
After more than 30~days, the mean and maximum absolute deviations of the intrinsic threshold component across a 16-bit PUF changed by only $1.31\%$ and $4.08\%$, respectively, relative to the initial measurement.
Although flux trapping prevented the readout of two cells during an intermediate measurement, their responses were successfully recovered after defluxing, with no bit flips observed.
To further assess response reliability across all eight PUF groups, we assumed that each PUF cell was subject to the mean ($0.0532\,\mu\mathrm{A}$) and maximum ($0.1698\,\mu\mathrm{A}$) absolute deviations of the intrinsic threshold measured in the 16-bit PUF.
At $V_m=0$, these two scenarios yielded estimated BER upper bounds of $3.91\%$ and $11.72\%$, respectively.

\input{tables/masking}

Despite the differences among these implementations, the experimental results demonstrate the feasibility of generating stable and device-specific PUF responses using AQFP buffers in cryogenic environments.
A potential advantage of this approach is that the PUF is implemented using the same basic circuit element employed in AQFP logic, enabling potential integration into peripheral circuits for quantum computing systems with relatively low additional hardware overhead.

%% file: tables/masking.tex
\begin{table}[!htbp]
\centering\footnotesize
\caption{Comparison of representative PUF implementations.}
\label{tab:puf-comparison}
\setlength{\tabcolsep}{1pt}
\begin{tabular*}{\linewidth}{@{\extracolsep{\fill}}lccccc@{}}
\toprule
PUF design & Comp. PUF~\cite{tao2016puf}
       & SRAM PUF~\cite{morris2023}\textsuperscript{b}
       & QuPUF~\cite{phalak2021}
       & QPUF 2.0~\cite{bathalapalli2025qpuf2} & \textbf{This work} \\
\midrule
Technology & CMOS & CMOS & Qubit & Qubit & AQFP \\
Evaluation & Sim. & Meas. & Meas. & Meas. & Meas. \\
PUFs / bits & 100/128 & 13/64k & 2/25 & 2/8 & 8/32 \\
Temperature & 298.15~K & 77~K & 15~mK & 15~mK & 4.2~K \\
Reliability & $\approx 3.1\%$ BER & $\approx 20\%$ BER & 8.88\% BER & 30\%\textsuperscript{a} & $\approx 3.91-11.72\%$ BER \\
Uniformity & $\approx49.5\%$ & $\approx 50\%$ & --- & 47.16\% & 49.61\% \\
Uniqueness & 50.04\% & 43\%--50\% & 55.3\% & 28\% & 51.00\% \\
\bottomrule
\end{tabular*}
\par\smallskip
\begin{minipage}{\linewidth}
\footnotesize\raggedright
\textsuperscript{a} Mean full-response reproducibility across two devices. The BER was not reported in the original study\par
\textsuperscript{b} Performance metrics were estimated from the intra-device HD (Fig.~7), uniformity (Fig.~8), and inter-device HD (Fig.~6) reported in the original study.
\end{minipage}
\end{table}

%% file: sections/conclusion.tex
\section{Conclusion}\label{sec:conclusion}
In this work, we experimentally demonstrated AQFP-based PUFs for cryogenic hardware identification.
By exploiting the distinct behavior of intrinsic and external threshold offsets under excitation polarity reversal, stable device-specific characteristics were extracted for PUF response generation.
Measurements at 4.2~K with 100~kHz excitation yielded a mean uniformity of $49.61\%$ and a mean uniqueness of $51.00\%$ across 256 PUF bits from two fabrication runs.
Repeated measurements of a 16-bit PUF more than 30~days apart yielded zero bit errors.
Calibrated serial readout was also experimentally demonstrated, and challenge voltage calibration was identified as a potential approach to further improving PUF response quality.
These results establish the feasibility of using AQFP devices for cryogenic PUF implementation and provide a basis for integrating hardware security primitives into superconducting computing systems.

%% file: main.bbl
\begin{thebibliography}{99}
\footnotesize
\raggedright
\setlength{\itemsep}{1pt}
\setlength{\parsep}{0pt}
\bibitem{suh2007} \href{https://doi.org/10.1145/1278480.1278484}{G. E. Suh and S. Devadas, Physical unclonable functions for device authentication and secret key generation, in Proc. 44th Design Automation Conference, pp. 9--14 (2007)}.
\bibitem{guajardo2007} \href{https://doi.org/10.1007/978-3-540-74735-2_5}{J. Guajardo, S. S. Kumar, G.-J. Schrijen and P. Tuyls, FPGA intrinsic PUFs and their use for IP protection, in Proc. Cryptographic Hardware and Embedded Systems (CHES 2007), LNCS 4727, pp. 63--80 (2007)}.
\bibitem{gassend2002} \href{https://doi.org/10.1145/586110.586132}{B. Gassend, D. Clarke, M. van Dijk and S. Devadas, Silicon physical random functions, in Proc. 9th ACM Conf. Computer and Communications Security (CCS 2002), pp. 148--160 (2002)}.
\bibitem{holcomb2009} \href{https://doi.org/10.1109/TC.2008.212}{D. E. Holcomb, W. P. Burleson and K. Fu, Power-up SRAM state as an identifying fingerprint and source of true random numbers, IEEE Trans. Comput. \textbf{58}, 1198--1210 (2009)}.
\bibitem{xiao2014sram} \href{https://doi.org/10.1109/HST.2014.6855578}{K. Xiao, M. T. Rahman, D. Forte, Y. Huang, M. Su and M. Tehranipoor, Bit selection algorithm suitable for high-volume production of SRAM-PUF, in \emph{Proc. IEEE Int. Symp. Hardware-Oriented Security and Trust}, pp. 101--106 (2014)}.
\bibitem{wang2022sram} \href{https://doi.org/10.1007/s10836-022-06006-x}{W. Wang, A. D. Singh and U. Guin, A systematic bit selection method for robust SRAM PUFs, J. Electron. Test. \textbf{38}, 235--246 (2022)}.
\bibitem{lee2019sram} \href{https://doi.org/10.1587/elex.16.20190296}{J. Lee, D.-W. Jee and D. Jeon, Power-up control techniques for reliable SRAM PUF, IEICE Electron. Express \textbf{16}, 20190296 (2019)}.
\bibitem{tao2016puf} \href{https://doi.org/10.1049/el.2016.0292}{S. Tao and E. Dubrova, Ultra-energy-efficient temperature-stable physical unclonable function in 65 nm CMOS, Electron. Lett. \textbf{52}, 805--806 (2016)}.
\bibitem{taneja2018} \href{https://doi.org/10.1109/JSSC.2018.2865584}{S. Taneja, A. B. Alvarez and M. Alioto, Fully synthesizable PUF featuring hysteresis and temperature compensation for 3.2\% native BER and 1.02 fJ/b in 40 nm, IEEE J. Solid-State Circuits \textbf{53}, 2828--2839 (2018)}.
\bibitem{morris2023} \href{https://doi.org/10.1145/3583781.3590247}{J. Morris, A. Abedin, C. Xu and J. Szefer, Fingerprinting quantum computer equipment, in Proc. Great Lakes Symposium on VLSI, pp. 117--123 (2023)}.
\bibitem{phalak2021} \href{https://doi.org/10.1109/JETCAS.2021.3077024}{K. Phalak, A. A. S. Saki, M. Alam, R. O. Topaloglu and S. Ghosh, Quantum PUF for security and trust in quantum computing, IEEE J. Emerg. Sel. Topics Circuits Syst. \textbf{11}, 333--342 (2021)}.
\bibitem{takeuchi2022} \href{https://doi.org/10.1587/transele.2021SEP0003}{N. Takeuchi, T. Yamae, C. L. Ayala, H. Suzuki and N. Yoshikawa, Adiabatic quantum-flux-parametron: a tutorial review, IEICE Trans. Electron. \textbf{E105.C}, 251--263 (2022)}.
\bibitem{takeuchi2013energy} \href{https://doi.org/10.1063/1.4790276}{N. Takeuchi, Y. Yamanashi and N. Yoshikawa, Measurement of 10 zJ energy dissipation of adiabatic quantum-flux-parametron logic using a superconducting resonator, Appl. Phys. Lett. \textbf{102}, 052602 (2013)}.
\bibitem{comparator2021} \href{https://doi.org/10.1109/TASC.2021.3061947}{N. Takeuchi, T. Yamae, H. Suzuki and N. Yoshikawa, An adiabatic superconductor comparator with 46 nA sensitivity, IEEE Trans. Appl. Supercond. \textbf{31} (2021)}.
\bibitem{delvaux2014} \href{https://doi.org/10.1007/978-3-662-44709-3_25}{J. Delvaux, D. Gu, D. Schellekens and I. Verbauwhede, Secure lightweight entity authentication with strong PUFs: Mission impossible?, in Proc. Cryptographic Hardware and Embedded Systems (CHES 2014), LNCS 8731, pp. 451--475 (2014)}.
\bibitem{delvaux2015} \href{https://doi.org/10.1109/TCAD.2014.2370531}{J. Delvaux, D. Gu, D. Schellekens and I. Verbauwhede, Helper data algorithms for PUF-based key generation: Overview and analysis, IEEE Trans. Comput.-Aided Des. Integr. Circuits Syst. \textbf{34}, 889--902 (2015)}.
\bibitem{dodis2008} \href{https://doi.org/10.1137/060651380}{Y. Dodis, R. Ostrovsky, L. Reyzin and A. Smith, Fuzzy extractors: How to generate strong keys from biometrics and other noisy data, SIAM J. Comput. \textbf{38}, 97--139 (2008)}.
\bibitem{ruhrmair2010} \href{https://doi.org/10.1145/1866307.1866335}{U. R\"uhrmair, F. Sehnke, J. S\"olter, G. Dror, S. Devadas and J. Schmidhuber, Modeling attacks on physical unclonable functions, in Proc. 17th ACM Conf. Computer and Communications Security (CCS 2010), pp. 237--249 (2010)}.
\bibitem{pappu2002} \href{https://doi.org/10.1126/science.1074376}{R. Pappu, B. Recht, J. Taylor and N. Gershenfeld, Physical one-way functions, Science \textbf{297}, 2026--2030 (2002)}.
\bibitem{bathalapalli2025qpuf2} \href{https://doi.org/10.1109/JIOT.2025.3606330}{V. K. V. V. Bathalapalli, S. P. Mohanty, C. Pan and E. Kougianos, QPUF 2.0: Exploring quantum physical unclonable functions for security-by-design of energy cyber-physical systems, IEEE Internet Things J. \textbf{12}, 49864--49883 (2025)}.
\bibitem{takeuchi2013aqfp} \href{https://doi.org/10.1088/0953-2048/26/3/035010}{N. Takeuchi, D. Ozawa, Y. Yamanashi and N. Yoshikawa, An adiabatic quantum flux parametron as an ultra-low-power logic device, Supercond. Sci. Technol. \textbf{26}, 035010 (2013)}.
\bibitem{filippov1995} \href{https://doi.org/10.1109/77.403031}{T. V. Filippov, Y. A. Polyakov, V. K. Semenov and K. K. Likharev, Signal resolution of RSFQ comparators, IEEE Trans. Appl. Supercond. \textbf{5}, 2240--2243 (1995)}.
\bibitem{luo2022} \href{https://doi.org/10.1038/s41598-022-24230-5}{W. Luo, O. Chen, N. Yoshikawa and N. Takeuchi, Scalable true random number generator using adiabatic superconductor logic, Sci. Rep. \textbf{12}, 20039 (2022)}.
\bibitem{luo2021lowauto} \href{https://doi.org/10.1109/TASC.2021.3070460}{W. Luo, N. Takeuchi, O. Chen and N. Yoshikawa, Low-autocorrelation random number generator based on adiabatic quantum-flux-parametron logic, IEEE Trans. Appl. Supercond. \textbf{31}, 1302305 (2021)}.
\bibitem{fourie2021moat} \href{https://doi.org/10.1088/1742-6596/1975/1/012027}{C. J. Fourie, N. Takeuchi, K. Jackman and N. Yoshikawa, Evaluation of flux trapping moat position on AQFP cell performance, J. Phys. Conf. Ser. \textbf{1975}, 012027 (2021)}.
\bibitem{blackburn2023synchronizer} \href{https://doi.org/10.1109/TASC.2023.3243186}{L. C. Blackburn, E. Golden, A. Wynn, A. Wagner and N. Gershenfeld, Design and simulation of phase synchronizer for adiabatic quantum flux parametron circuits, IEEE Trans. Appl. Supercond. \textbf{33}(5), 1--5 (2023)}.
\bibitem{yamauchi2024dualmode} \href{https://doi.org/10.1088/1361-6668/ad55ce}{T. Yamauchi, N. Takeuchi, N. Yoshikawa, H. San and O. Chen, Dual-mode neuron design with deterministic and non-deterministic operations using adiabatic superconductor devices, Supercond. Sci. Technol. \textbf{37}, 095027 (2024)}.
\bibitem{luo2021nonadiabatic} \href{https://www.ieice.org/publications/ken/summary.php?contribution_id=112034}{W. Luo, N. Takeuchi, O. Chen and N. Yoshikawa, Design and evaluation of random number generators based on non-adiabatic quantum-flux-parametron gates, IEICE Tech. Rep. \textbf{120}(313), SCE2020-20, 19--23 (2021)}.
\bibitem{josim2019} \href{https://doi.org/10.1109/TASC.2019.2897312}{J. A. Delport, K. Jackman and C. J. Fourie, JoSIM---Superconductor SPICE simulator, IEEE Trans. Appl. Supercond. \textbf{29} (2019)}.
\bibitem{liucnt2025} \href{https://doi.org/10.1038/s41467-025-63739-x}{Y. Liu {et al.}, Chip-scale reconfigurable carbon nanotube physical unclonable functions, Nat. Commun. \textbf{16}, 8705 (2025)}.
\bibitem{nist} \href{https://doi.org/10.6028/NIST.SP.800-22r1a}{A. Rukhin {et al.}, A Statistical Test Suite for Random and Pseudorandom Number Generators for Cryptographic Applications, NIST SP 800-22 Rev. 1a (2010)}.
\end{thebibliography}
